\documentclass[%
reprint,
 amsmath,amssymb,
 aps,
prb,
]{revtex4-2}

\usepackage{graphicx}                                   
\usepackage{amsmath}                                    
\usepackage{amssymb}                                    
\usepackage[colorlinks=true, allcolors=blue]{hyperref}  
\usepackage{braket}                                     
\usepackage{float}                                      
\usepackage{calc}                                       
\usepackage{orcidlink}                                  
\usepackage[normalem]{ulem}                             
\usepackage{bm}                                         
\usepackage{color}
\usepackage{placeins}
\usepackage{multirow}
\usepackage{booktabs}

\graphicspath{ {./images/} }
\begin{document}

\title{Geometry-Dependent Spatial Organization of Magnetic Skyrmions in a Penrose Quasicrystal}

\author{Reivienne Jei Laxamana
\orcidlink{0009-0004-8294-0801}}
\email{laxamana@phys.sci.hokudai.ac.jp}

\author{Satoru Hayami
\orcidlink{0000-0001-9186-6958}}
\email{hayami@phys.sci.hokudai.ac.jp}
\affiliation{Department of Physics, Hokkaido University, Sapporo 060-0810, Japan}

\date{\today}

\begin{abstract}
We investigate magnetic skyrmions in a two-dimensional Penrose quasicrystal using a classical Heisenberg model with Dzyaloshinskii--Moriya interactions (DMI) and an external magnetic field.
Using Landau--Lifshitz--Gilbert simulations, we obtain a magnetic phase diagram featuring spiral, skyrmion-crystal, and quasi-ferromagnetic (QFM) states.
Skyrmion textures persist as metastable configurations over a finite field range beyond the region where the skyrmion-crystal state is energetically favored.
The preferred skyrmion-core positions depend on the local vertex environment, magnetic field, and DMI strength.
The $S_5$ vertices are favored over a broad parameter range, while $S_4$ and $S_3$ vertices become more prominent at larger DMI strengths.
For isolated skyrmions seeded on a QFM background, the $S_5$-A environment has the lowest energy difference among the six environments examined.
We also calculate a filling-dependent topological Hall response using a real-space Kubo formulation of the Kondo lattice model.
Our results highlight the role of local lattice geometry in the spatial organization of magnetic skyrmions in quasicrystals.
\end{abstract}

\maketitle

\section{Introduction}

Magnetic skyrmions are topologically nontrivial spin textures characterized by a nonzero skyrmion number, which describes the winding of the local magnetization in real space~\cite{bogdanov1989,bogdanov1994,nagaosa2013}.
Their nanoscale dimensions and stability against moderate perturbations have attracted considerable interest in both fundamental magnetism and potential spintronic applications~\cite{zhang2020skyrmion,Petrovi_RevModPhys.97.031001,Fert2013Track,Sampaio2013}. 
In noncentrosymmetric magnets, skyrmion crystals can be stabilized through the competition between Dzyaloshinskii--Moriya interactions (DMI), ferromagnetic exchange interactions, and external magnetic fields.
Skyrmion crystals can also emerge in centrosymmetric magnets without DMI through competing exchange interactions (magnetic frustration), magnetic anisotropy, and effective higher-order spin interactions mediated by itinerant electrons~\cite{Okubo_PhysRevLett.108.017206,leonov2015,Hayami_PhysRevB.94.174420,Hayami2020Degeneracy,Ozawa_PRL118_147205,hayami2024stabilization}.
These mechanisms have motivated extensive studies of various skyrmion-hosting materials with periodic lattice geometries and magnetic interactions~\cite{kurumaji2019skyrmion,hirschberger2019skyrmion,khanh2020nanometric,takagi2022square,yoshimochi2024multi,paddison2022magnetic,nakamura2025magnetic,Muhlbauer2009,Yu2010RealSpace,Heinze2011}.
Beyond periodic crystals, magnetic skyrmions have also been investigated in structurally disordered systems~\cite{ma2019amorphous,Montoya_PhysRevB.95.224405}.
More recently, theoretical studies have extended the investigation of skyrmions to quasiperiodic lattices~\cite{christian2026quasicrystal}, raising questions about how the absence of translational symmetry and the diversity of local coordination environments affect their stability and spatial organization.

\begin{figure}[t]
    \centering
 \includegraphics[width=\columnwidth]{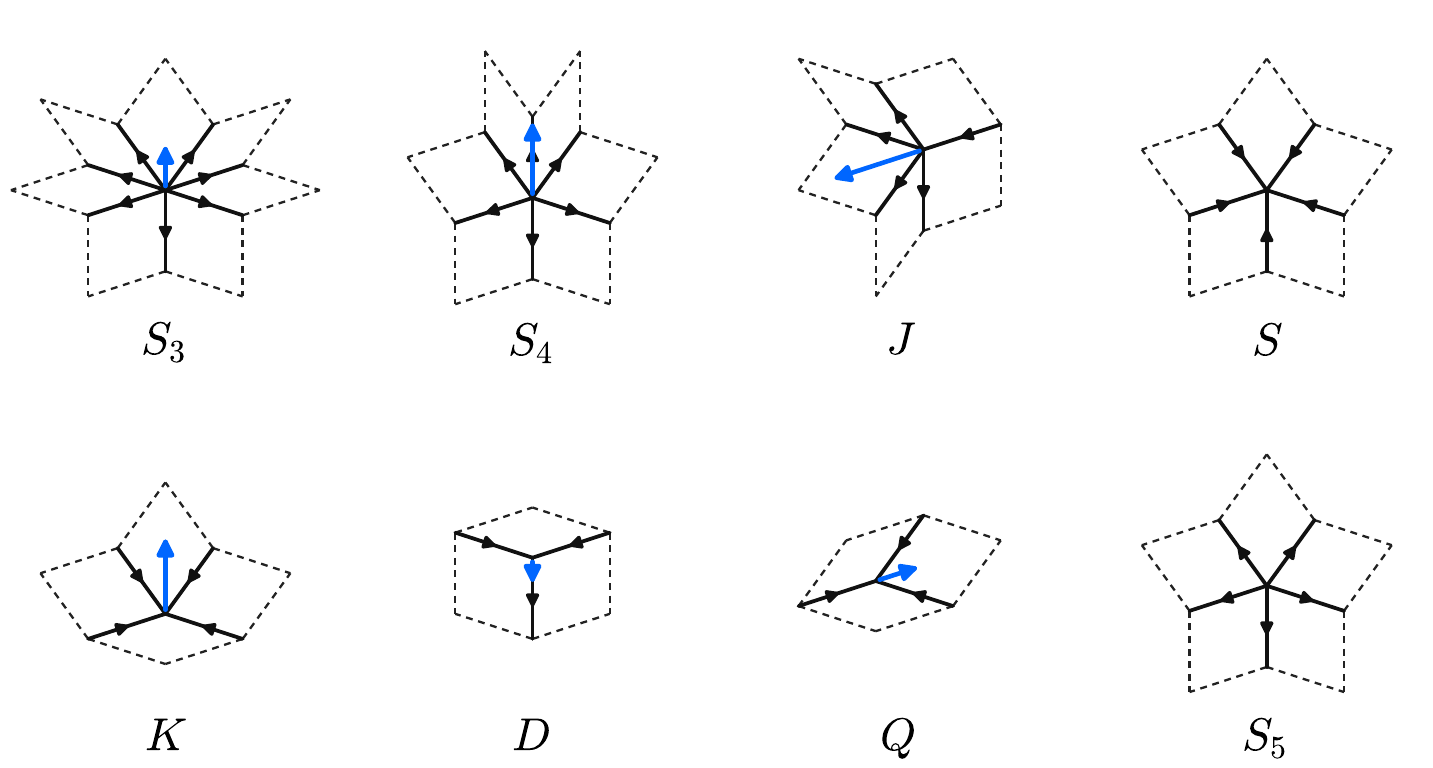}%
    \caption{Eight inequivalent local vertex environments of the Penrose tiling, classified according to their surrounding rhombic tiles~\cite{DEBRUIJN198139}.
 The black arrows indicate the individual bond contributions to the DMI effective field for a uniformly polarized configuration $\mathbf{S}_i=\hat{\mathbf{z}}$, and the blue arrows indicate their vector sum as denoted in Eq.~\eqref{eq:dmi_field}. These arrows represent effective fields; the corresponding precessional torque is proportional to $\mathbf{S}_i\times\mathbf{H}_i^{\rm DMI}$.
    }
 \label{fig:penrose_sites}
\end{figure}

Quasicrystals possess long-range orientational order without conventional translational periodicity, as established by the discoveries of icosahedral and decagonal quasicrystals~\cite{Shechtman_PhysRevLett.53.1951,Bendersky_PhysRevLett.55.1461,Levine_PhysRevLett.53.2477}.
A representative two-dimensional quasiperiodic structure is the Penrose tiling, which exhibits fivefold rotational symmetry and self-similar geometrical arrangements.
Its quasiperiodic structure can be constructed through a projection from a higher-dimensional periodic lattice~\cite{DEBRUIJN198139}.
The Penrose tiling contains several inequivalent local coordination environments, which can be classified according to their surrounding tile configurations.
Figure~\ref{fig:penrose_sites} illustrates the eight local vertex types considered in the present study.
Previous investigations have demonstrated that the quasiperiodic geometry influences various physical properties, including magnetic excitations~\cite{Szallas2008SpinWaves,Inoue2026Superconfined}, electronic states~\cite{Kumar1986Electronic,Collins2017Imaging,Sutherland1986,Kohmoto1986}, local magnetic properties~\cite{Jagannathan2007Penrose,Koga2017Antiferromagnetic,Wessel2003}, and superconducting
correlations~\cite{Sakai2017Superconductivity, Hori2024SelfConsistent}.
These findings suggest that the inequivalent local environments of the Penrose lattice may also play an important role in determining the spatial distribution of topological magnetic textures.

Recent theoretical work by Chinellato \textit{et al.} has demonstrated that magnetic skyrmions can be stabilized in a two-dimensional quasiperiodic lattice composed of square and triangular tiles~\cite{christian2026quasicrystal}.
They showed that the quasiperiodic geometry produces a spatially varying pinning landscape, where skyrmion--skyrmion interactions lead to field-dependent skyrmion configurations and a tunable topological Hall response.
These findings highlight the importance of local geometrical environments in determining the properties of skyrmions in quasiperiodic systems~\cite{Muller2015,Stosic2017,Hanneken2016}.
An interesting question is how the spatial organization of skyrmions depends on the distinct local coordination environments of other quasiperiodic geometries, particularly the Penrose lattice with its fivefold symmetry.
Even on periodic lattices, lattice discreteness can select whether skyrmion cores are located on lattice sites or at interstitial positions~\cite{HayamiYambe2021Locking}.

The remaining sections are organized as follows.
In Sec.~\ref{sec:methods}, we discuss the Heisenberg model with DMI and Zeeman fields.
We perform Landau--Lifshitz--Gilbert (LLG) simulations and use the skyrmion number to characterize the resulting magnetic states.
In Sec.~\ref{sec:phase_diagram}, we construct a magnetic phase diagram as a function of $D$ and $H_z$.
Section~\ref{sec:metastability} discusses the persistence of metastable skyrmions beyond the stability region of the SkX state.
Our main finding regarding the geometry-based skyrmion organization in the Penrose lattice is discussed in Sec.~\ref{sec:skyrmion_organization}.
Taking the magnetic states from our LLG simulations, we discuss our topological Hall calculations in Sec.~\ref{sec:hall}.
Finally, we summarize our findings in Sec.~\ref{sec:summary}.

\section{Model and Method} \label{sec:methods}

We consider a classical spin model on a two-dimensional Penrose tiling, consisting of the nearest-neighbor ferromagnetic exchange interaction, DMI, and a magnetic field applied perpendicular to the tiling plane~\cite{Dzyaloshinsky1958,Moriya1960}.
The Hamiltonian is given by

\begin{equation}
    \begin{split}
    \mathcal{H} =& J_1\sum_{\braket{i, j}}\mathbf{S}_i\cdot\mathbf{S}_j 
    + D\sum_{\braket{i, j}}
    \left(\mathbf{u}_{ij}\times\mathbf{\hat{z}}\right)
    \cdot\left(\mathbf{S}_i\times\mathbf{S}_j\right) \\
    &- H_z\sum_i S_{i}^{z},
    \end{split}
    \label{eq:heisenberg}
\end{equation}
where $\mathbf{S}_i$ represents a classical spin of unit length, $|\mathbf{S}_i|=1$, at site $i$.
The parameters $J_1<0$ and $D$ denote the ferromagnetic exchange and DMI strengths, respectively, and $H_z$ is the magnetic field along the $z$ direction.
The summation $\langle i,j\rangle$ runs over nearest-neighbor bonds, each counted once. 
We define $\mathbf{u}_{ij}=(\mathbf{r}_j-\mathbf{r}_i)/ |\mathbf{r}_j-\mathbf{r}_i|$ as the unit vector along the bond from site $i$ to site $j$, satisfying $\mathbf{u}_{ji}=-\mathbf{u}_{ij}$.
The DMI vectors are thus perpendicular to the bonds within the tiling plane~\cite{Rohart2013}.

The Penrose lattice is constructed from a quasiperiodic arrangement of rhombic tiles and can be generated through a projection from a higher-dimensional periodic lattice~\cite{DEBRUIJN198139}.
We utilize the self-similarity of the Penrose tiling to generate larger lattices from smaller ones through Robinson triangle decomposition of the rhombic tiles~\cite{RobinsonTriangles}.
The specifics of Penrose lattice construction and Robinson triangle decomposition are discussed in Appendix~\ref{sec:penrose_construction}.
Two sites are regarded as nearest neighbors when they are connected by an edge of the Penrose tiling.
The Penrose lattice contains inequivalent local coordination environments, which can be classified into eight vertex types, as illustrated in Fig.~\ref{fig:penrose_sites}.
These local geometrical differences are expected to influence the magnetic textures stabilized by the competition between exchange interactions, DMI, and the external magnetic field.

An important consequence of the local bond geometry is that a perfectly field-polarized configuration is not necessarily a stationary state of the Hamiltonian in the presence of DMI~\cite{christian2026quasicrystal}.
For a uniform spin configuration $\mathbf{S}_i=\hat{\mathbf{z}}$, the DMI contribution to the local effective field is
\begin{equation}
    \mathbf{H}_{i}^{\rm DMI} = -D\sum_{j\in\mathcal{N}(i)}\mathbf{u}_{ij},
    \label{eq:dmi_field}
\end{equation}
where $\mathcal{N}(i)$ denotes the set of nearest neighbors of site $i$.
Consequently, a nonvanishing sum $\sum_{j\in\mathcal{N}(i)}\mathbf{u}_{ij}$ produces a transverse effective field and a finite torque on the uniformly polarized spins.
In contrast to locally balanced bond configurations, such geometrical environments can therefore favor small transverse spin components even at high fields.
This nearly field-polarized state has been termed a quasi-fully polarized (QFP) state in previous work on quasiperiodic lattices~\cite{christian2026quasicrystal}. Here, we refer to it as a quasi-ferromagnetic (QFM) state.

To obtain low-energy magnetic configurations on the Penrose lattice, we numerically solve the stochastic LLG equation~\cite{laxamana2026,Gilbert2004,Brown1963},
\begin{equation}
    \frac{d\mathbf{S}}{dt} = -\gamma\mathbf{S}\times\left(-\frac{\partial \mathcal{H}}{\partial\mathbf{S}} + \mathbf{h}_T(t)\right) + \alpha\mathbf{S}\times\frac{d\mathbf{S}}{dt},
    \label{eq:llg}
\end{equation}
where $\gamma$ is the gyromagnetic ratio, $\alpha$ is the Gilbert damping constant, and $\mathbf{h}_{i}^{\rm T}(t)$ represents a time-dependent stochastic thermal field.
The thermal field is introduced during the annealing process to help the system escape metastable configurations and explore lower-energy states. 
During $0\leq t\leq t_1$, the time-dependent thermal field is independently applied to all spin components at all sites using Gaussian noise with variance $\sigma^2 = 2k_{\rm B}\alpha T(1-t/t_1)/(\hbar\gamma^2\Delta t)$.

We use a low temperature $T=0.05$ to prevent the thermal field from destroying the general spin configuration.
We integrate Eq.~\eqref{eq:llg} using a second-order Adams--Bashforth scheme with a time step $\Delta t=0.02$.
During the annealing stage, the temperature is gradually reduced from $T=0.05$ to zero over a time interval $t_1=1000$.
The thermal field is then switched off, and the spin configuration is further relaxed at zero temperature for an additional time $t_2=1000$--$2000$.
We set $\gamma=1$, $\alpha=0.5$, $\hbar=1$, and $k_{\rm B}=1$ throughout the simulations.
After fixing $J_1=-1$ in Eq.~\eqref{eq:heisenberg} for all simulations, we use $|J_1|=1$ and $a=1$ as the unit of energy and length, respectively.
Unless otherwise specified, calculations are performed on a finite Penrose lattice containing $N=1961$ spins.
We discuss the lattice size dependence of our results in Appendix~\ref{sec:size_dependence}.

The skyrmion number $n_{\rm sk}$ was used to characterize the topology of the resulting magnetic textures, as seen in~Fig.~\ref{fig:phase_diagram}.
We use the solid-angle method on a triangulated Penrose lattice, constructed by dividing each rhombic tile along its short diagonal into oriented triangles with spins $\{\mathbf{S}_i,\mathbf{S}_j,\mathbf{S}_k\}$~\cite{BergLuscher1981}.
The skyrmion number $n_{\rm sk}$ is defined by summing up the solid angle $\Omega_{ijk}$ over all oriented triangles:
\begin{equation}
    \begin{gathered}
        n_{\rm sk} = \frac{1}{4\pi}\sum_{\langle i, j, k\rangle}\Omega_{ijk}\\
        \tan\left(\frac{\Omega_{ijk}}{2}\right) = \frac{\mathbf{S}_i \cdot\left(\mathbf{S}_j \times \mathbf{S}_k\right)}{1 + \mathbf{S}_i \cdot \mathbf{S}_j + \mathbf{S}_j \cdot \mathbf{S}_k + \mathbf{S}_k \cdot \mathbf{S}_i},
    \end{gathered}
    \label{eq:nsk}
\end{equation}
where the sum runs over the oriented triangles of the triangulated Penrose lattice and $\Omega_{ijk}$ has values from $(-2\pi,2\pi]$.
Because we impose open boundary conditions, $n_{\rm sk}$ is not necessarily integer-valued.
For configurations containing well-defined skyrmions, we interpret $|n_{\rm sk}|$ as an approximate measure of their number, while retaining the noninteger values when reporting the calculated topological charge.

\section{Results and Discussion}

\subsection{Magnetic phase diagram} \label{sec:phase_diagram}

We first conduct preliminary simulations to get an overview of the stable magnetic phases for various DMI strengths $D$ and external magnetic field $H_z$ values.
The preliminary simulations start from random spin configurations and relax without a stochastic thermal field [$\mathbf{h}_{i}^{\rm T}(t)=0$].
We identify three types of magnetic states: a spiral state, a skyrmion crystal (SkX) state, and a QFM state.
The relaxed configurations are spiral-like at low fields, while SkX configurations are obtained at intermediate fields.
The overall sequence resembles that found in conventional DMI-stabilized skyrmion systems~\cite{Han2010}, with a QFM state replacing the perfectly field-polarized state at high fields.

\begin{figure}[H]
 \centering
 \includegraphics[width=0.9\columnwidth]{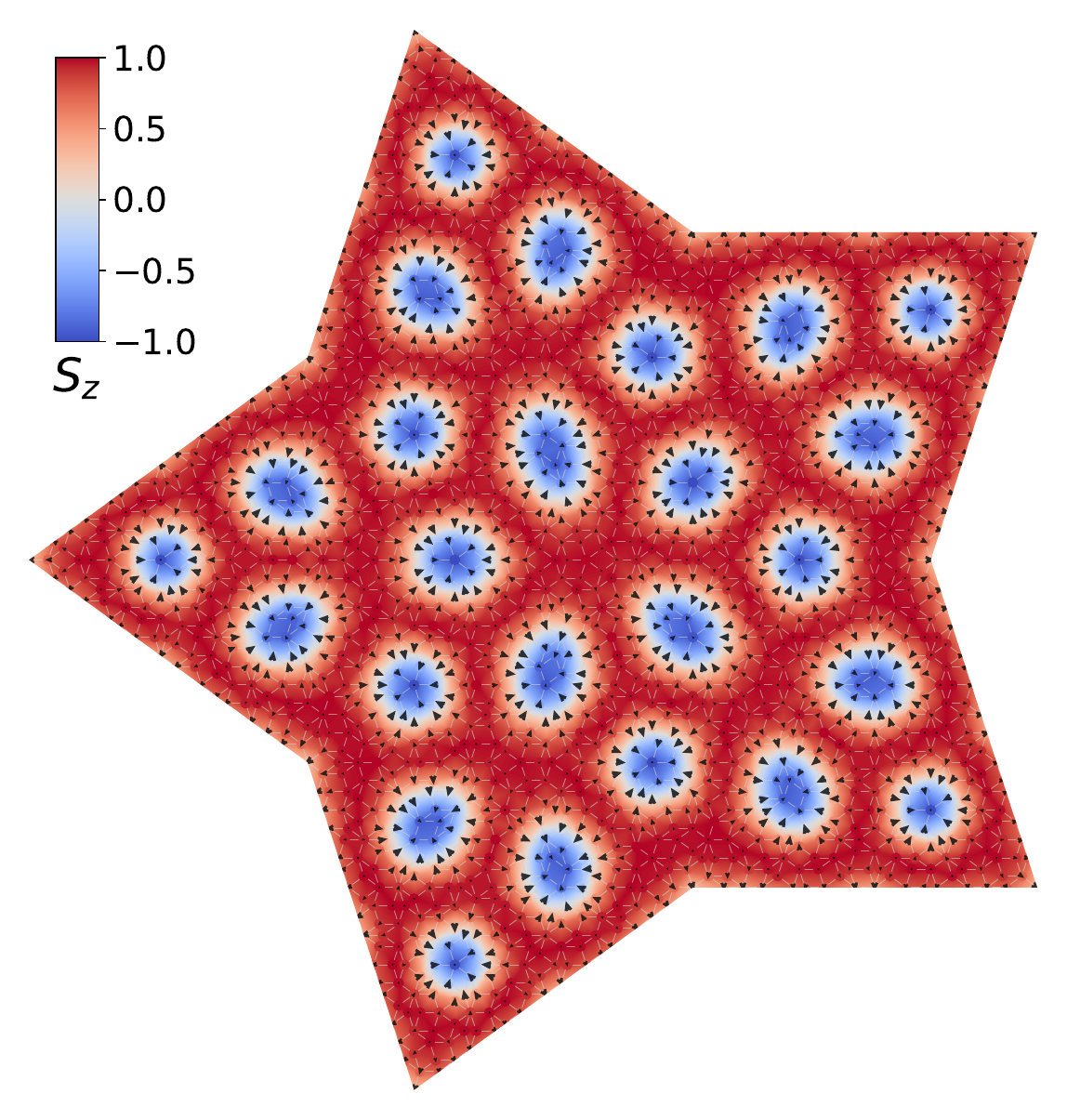}%
 \caption{Real-space spin configuration of a skyrmion crystal with $n_{\rm sk}=-25$ at $D=1$ and $H_z=0.4$, obtained by relaxing an initially random spin configuration. The color represents the out-of-plane spin component $S_i^z$.}
    \label{fig:skx}
\end{figure}

As a visual guide, Fig.~\ref{fig:skx} shows a representative real-space spin configuration of the SkX state obtained at $D = 1$ and $H_z = 0.4$.
The out-of-plane spin component $S^z_i$ exhibits multiple localized regions with spins oriented opposite to the applied magnetic field, surrounded by spins predominantly aligned with the field.
These structures form a skyrmion ensemble distributed over the quasiperiodic lattice.
Unlike a conventional skyrmion crystal on a periodic lattice, the spatial arrangement of the skyrmion cores does not exhibit a simple translational periodicity.
The corresponding skyrmion number is $n_{\rm sk} = -25$, indicating the presence of multiple topological spin textures.

A characteristic feature of the Penrose lattice is the emergence of the QFM state rather than a perfectly field-polarized state.
The inequivalent local bond geometries can produce nonvanishing transverse components of the DMI effective field even for a uniform spin configuration.
Consequently, the spins generally exhibit small deviations from the field direction, resulting in a nearly polarized but noncollinear magnetic state.
The QFM state thus reflects the influence of the local quasiperiodic geometry on the magnetic configuration.

We define the magnetization per site as $M_z=N^{-1}\sum_i S_i^z$ and use it together with $n_{\rm sk}$ to characterize the magnetic configurations.
Table~\ref{tab:phase_classification} summarizes the operational criteria used to classify the lowest-energy configurations in the phase-diagram calculation.
The priority column denotes the order of classification between phases.
First, we check if the configuration fits our QFM classification and if it doesn't, we proceed with sequentially checking SkX and spiral criteria.
Due to the interplay of quasiperiodicity with open-boundary conditions, spirals do not fully wrap around the lattice and could be cut into unconventional, shorter spirals. 
These shorter spirals exhibit a finite skyrmion number, even when the overall real-space spin configuration resembles a spiral phase.
To address this, we introduce a tolerance for the skyrmion number criteria when categorizing between SkX and spiral phases.
This tolerance ($|n_{\rm sk}|\le 20$) was determined from the maximum $n_{\rm sk}$ found among low magnetization phases ($M_z\le 0.2$) at $H_z=0, 0.2$.
The unclassified category is a catch-all for classifying configurations that cannot be classified under any of the three categories: QFM, SkX, and spiral.
The metastable configurations followed during magnetic-field sweeps are considered separately.

\begin{table}[H]
\centering
\caption{Sequential classification of the lowest-energy configurations used to construct Fig.~\ref{fig:phase_diagram}, based on the magnetization per site $M_z$ and skyrmion number $n_{\rm sk}$.}
\label{tab:phase_classification}
\begin{tabular*}{\columnwidth}{@{\extracolsep{\fill}}cccc}
\toprule
Priority & Phase & $M_z$ & $n_{\rm sk}$ \\
\midrule
1 & QFM    & $M_z \ge 0.9$ & $|n_{\rm sk}| < 0.5$ \\
2 & SkX    & $M_z > 0.2$   & $|n_{\rm sk}| > 0.5$ \\
3 & Spiral & $M_z\le 0.2$  & $|n_{\rm sk}| \le 20$\\
4 & Unclassified & else & else \\
\bottomrule
\end{tabular*}
\end{table}

Targeting the three magnetic states in the preliminary simulations, we ran additional simulations on a wider $D$--$H_z$ plane with $D, H_z\in[0, 5]$.
For each $(D, H_z)$ on the $25\times 26$ grid, we ran 5 simulations with different initial spin configurations: spiral, skyrmion crystal, ferromagnetic, and 2 random spin configurations.
Here, the spiral and skyrmion crystal spin configurations are sourced from the preliminary simulations.
The ferromagnetically initialized simulation is relaxed without a thermal field to obtain a QFM configuration; the other four simulations include the annealing stage described in Sec.~\ref{sec:methods}.
For each parameter set $(D,H_z)$, we compare the energies after relaxation and select the lowest-energy configuration among the five runs.
We classify this configuration using Table~\ref{tab:phase_classification}; this procedure provides a numerical estimate of the phase diagram within the set of initial states examined.

\begin{figure}[H]
 \centering
    \includegraphics[width=\columnwidth]{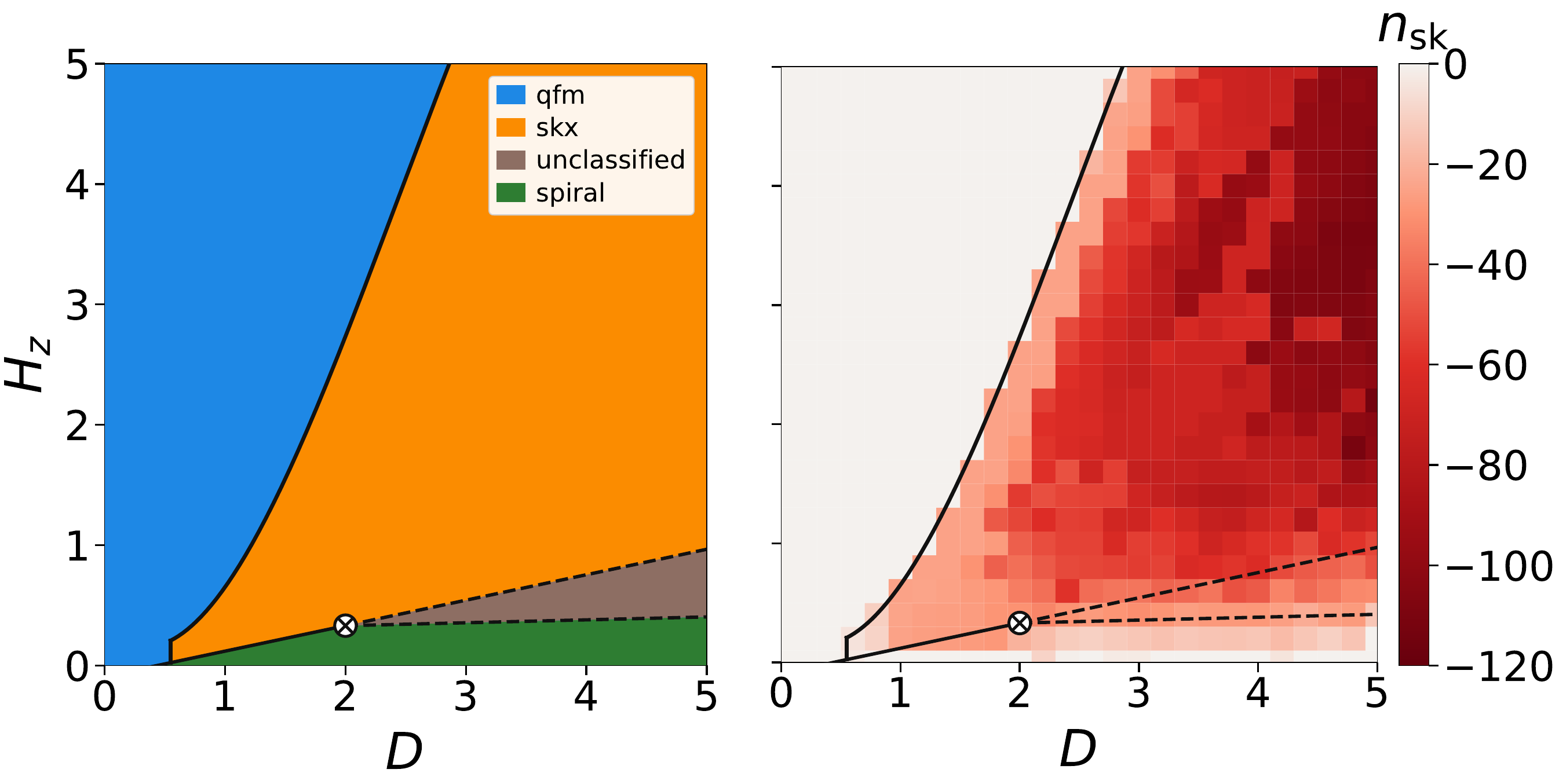}%
 \caption{
 (a) Magnetic phase diagram in the $D$--$H_z$ plane, obtained by comparing the energies of spin configurations relaxed from five different initial states: skyrmion crystal, spiral, ferromagnetic, and two random configurations.
 The solid and broken lines serve as guides to the eye.
 The mark at $D=2$ flags the onset of the unclassified phase, wherein the ground state spin configuration did not satisfy the operational criteria for the QFM, SkX, or spiral categories in Table~\ref{tab:phase_classification}
 (b) Skyrmion number $n_{\rm sk}$ of the lowest-energy configuration obtained at each $D$ and $H_z$.
    }
 \label{fig:phase_diagram}
\end{figure}

\begin{figure}[H]
    \centering
 \includegraphics[width=\columnwidth]{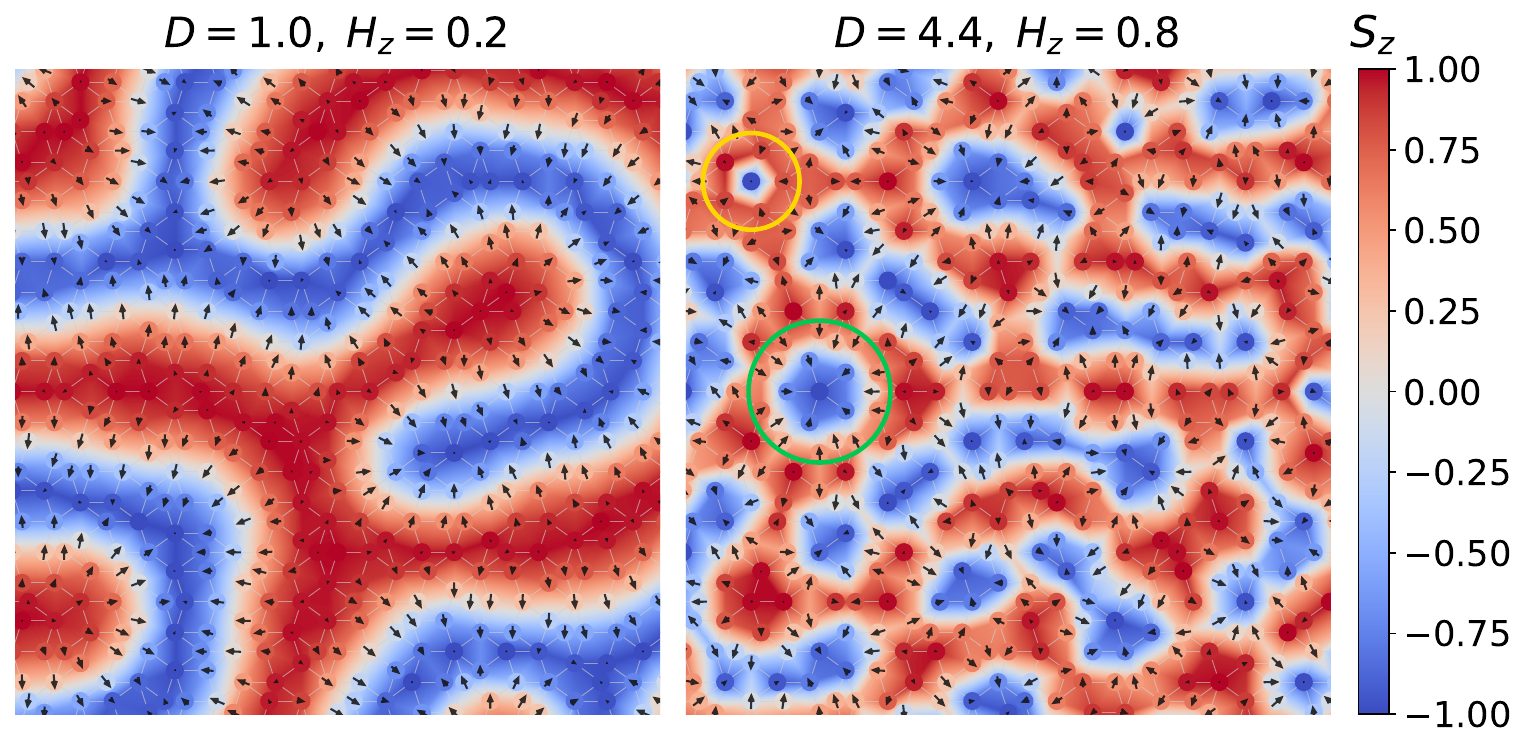}%
    \caption{Enlarged views of the real-space spin configurations with $(D,H)=(1, 0.2)$ on the left and $(D,H)=(4.4, 0.8)$ on the right. The color represents the out-of-plane spin component $S^z_i$. The yellow and green circles enclose a compact and wide skyrmion, respectively.
 }
 \label{fig:spiral_blur}
\end{figure}

Figure~\ref{fig:phase_diagram}(a) shows the resulting numerical phase diagram in the $D$--$H_z$ plane, and Fig.~\ref{fig:phase_diagram}(b) shows the skyrmion number of the lowest-energy configuration obtained at each $(D,H_z)$.
A finite skyrmion number is found in the SkX region, while its magnitude generally increases with increasing DMI strength.
This behavior is consistent with the formation of a larger number of skyrmions as the characteristic length scale of the magnetic texture decreases.
The variation of $n_{\rm sk}$ within the SkX region also indicates that the number of skyrmions can be controlled by the DMI strength and magnetic field.
At large DMI strengths, the spin textures vary on the scale of the lattice spacing, making the distinction between SkX and spiral configurations less clear.
In Fig.~\ref{fig:phase_diagram}, we mark phases with unclear distinction between SkX and spiral phases as unclassified.
An example of this unclassified phase can be observed in Fig.~\ref{fig:spiral_blur} where the spin configuration at high-DMI ($D=4.4$) contains the characteristics of both spiral and skyrmion textures.
Rather than long, continuous lines found in conventional spiral textures, the real-space spin configuration contains shorter, more isolated spiral-like textures.
While conventional skyrmion textures were found within the same spin configuration, they have drastically different skyrmion radii $r_{\rm sk}$ whereas conventional SkX phases have similar radii among skyrmions.
Here, we define $r_{\rm sk}$ to be the distance between the skyrmion core (an $S_5$ site) and the nearest skyrmion boundary site with $S_z>0.5$.
In Fig.~\ref{fig:spiral_blur}, compact ($r_{\rm sk} =1a$) and wide ($r_{\rm sk} \approx 2.62a$) skyrmions are enclosed by yellow and green circles, respectively.
As the high-DMI spin configurations does not clearly align with either spiral or SkX phase, we propose more caution when distinguishing between the two.
The high-DMI part of Fig.~\ref{fig:phase_diagram} should therefore be interpreted according to the operational criteria in Table~\ref{tab:phase_classification}, rather than as an unambiguous identification of distinct phases.

Although the overall magnetic phase diagram resembles that of conventional DMI-stabilized skyrmion systems, the Penrose lattice provides inequivalent local environments that can influence the positions of individual skyrmions.
In Sec.~\ref{sec:skyrmion_organization}, we examine how these geometrical environments influence the spatial organization of skyrmion cores and how the preferred positions evolve with $D$ and $H_z$.

\subsection{Metastability of skyrmions under magnetic fields}
\label{sec:metastability}

We examine the persistence of skyrmions under magnetic fields beyond the stability region of the SkX state.
As shown in Fig.~\ref{fig:phase_diagram}(a), the QFM state becomes energetically favorable at sufficiently high magnetic fields.
Nevertheless, skyrmion configurations may remain metastable even when they no longer correspond to the lowest-energy state obtained in our simulations~\cite{Oike2016}.
To examine this possibility, we perform LLG simulations at $D=1$, starting from a SkX configuration obtained at $H_z=0.4$ and increasing the magnetic field into the QFM region.
The increase in magnetic field is incremental with step $\Delta H_z=0.05$ and the relaxed configuration at the preceding field as the initial state for each subsequent simulation.

\begin{figure}[H]
    \centering
 \includegraphics[width=0.9\columnwidth]{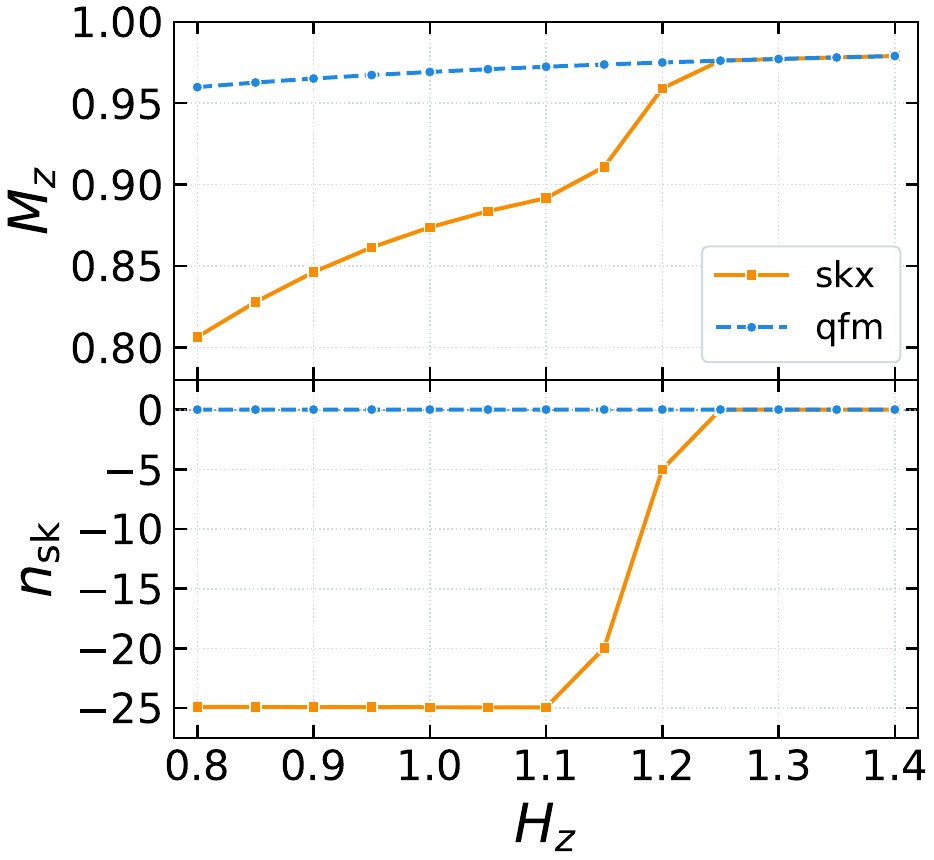}%
    \caption{Magnetic-field dependence of (a) the out-of-plane magnetization $M_z$ and (b) the skyrmion number $n_{\rm sk}$ at $D=1$ in the high-field region ($H_z\geq0.8$), where the quasi-ferromagnetic (QFM) state is energetically favored. Results obtained from SkX-initialized simulations are compared with those for the QFM state.}
    \label{fig:metastability}
\end{figure}

Figure~\ref{fig:metastability} shows the magnetic-field dependences of the out-of-plane magnetization $M_z$ and skyrmion number $n_{\rm sk}$ for $0.8\leq H_z\leq1.4$.
For comparison, the corresponding quantities for the lowest-energy QFM configurations are also shown. 
Although the QFM state is energetically favored throughout this field range, the SkX-initialized simulations retain a finite skyrmion number over a substantial interval.
This demonstrates that skyrmion textures can persist as metastable configurations beyond the SkX stability region.

At relatively low fields within this interval, the skyrmion number remains approximately constant at $n_{\rm sk}=-25$, while the magnetization gradually increases with $H_z$.
The nearly constant skyrmion number indicates that the number of surviving topological textures is maintained despite the increasing tendency of the spins to align with the applied field.
As the magnetic field increases further, the magnitude of $n_{\rm sk}$ decreases in a stepwise manner, accompanied by an increase in the magnetization.
This behavior is consistent with the successive disappearance of individual skyrmions from the metastable configuration.
Eventually, the skyrmion number approaches zero, and the spin configuration becomes nearly field polarized.

These results demonstrate that skyrmions can persist as metastable configurations in the QFM region.
However, the present calculations do not determine the energy barriers against skyrmion annihilation.
Quantifying the role of geometrical pinning in this metastability would require an analysis of the annihilation pathways and the associated energy barriers~\cite{Bessarab2018,Rohart2016}.
We next examine the geometry-dependent site selectivity of skyrmion cores in Sec.~\ref{sec:skyrmion_organization}.

\subsection{Geometry-dependent skyrmion organization}
\label{sec:skyrmion_organization}

The Penrose tiling contains inequivalent vertex environments characterized by different coordination numbers and bond arrangements.
We investigate how these geometrical differences affect the preferred positions of skyrmion cores and how this site selectivity evolves with the magnetic field and DMI strength.

\begin{figure}[H]
    \centering
 \includegraphics[width=\columnwidth]{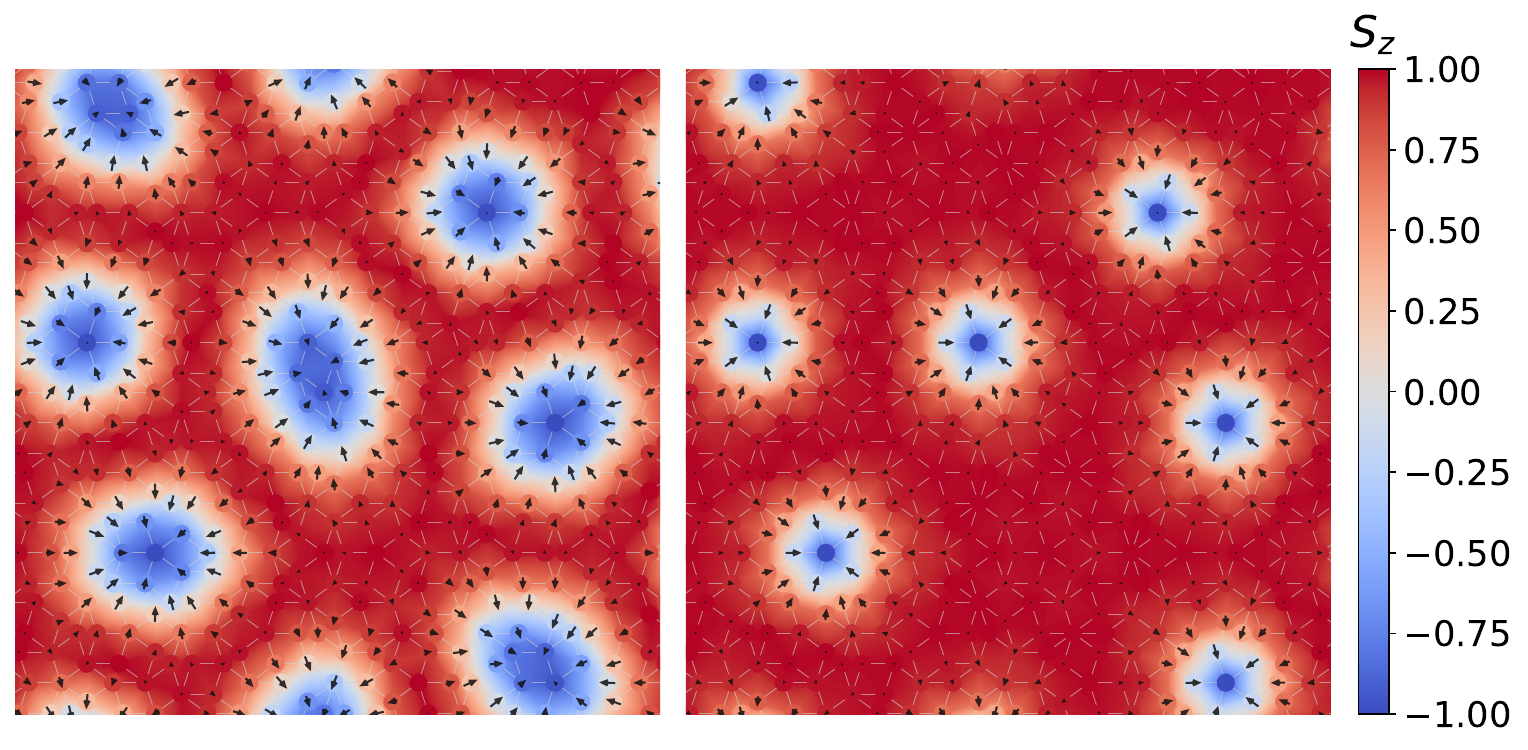}%
    \caption{Enlarged views of the real-space spin configurations at $H_z=0.4$ (left) and $H_z=0.8$ (right) for $D=1$. 
    The color represents the out-of-plane spin component $S_i^z$.}
    \label{fig:skx_movement}
\end{figure}

We first examine the magnetic-field dependence at $D=1$.
Figure~\ref{fig:skx_movement} compares enlarged views of the spin configurations at $H_z=0.4$ and $0.8$.
At the higher field, the skyrmion cores become more localized, consistent with the field-induced shrinkage observed in other skyrmion systems~\cite{Romming_PhysRevLett.114.177203}.
In the present Penrose lattice, the cores preferentially occupy $S_5$ vertices at $H_z=0.8$.
This behavior indicates that the magnetic field affects both the localization of individual skyrmion cores and their preferred positions within the quasiperiodic lattice.

To quantify this site selectivity, we classify the skyrmion cores according to the eight inequivalent vertex types illustrated in Fig.~\ref{fig:penrose_sites}.
We exclude outermost sites with incomplete coordination environments from the vertex-resolved occupation analysis.
For a given vertex type $\eta$, we define $N_\eta$ as the number of vertices belonging to that type and $n_{\rm sk}^{\eta}(D,H_z)$ as the number of skyrmion cores assigned to those vertices.
The corresponding occupation fraction is
\begin{equation}
    p_\eta(D,H_z) = \frac{n_{\rm sk}^{\eta}(D,H_z)}{N_\eta}.
    \label{eq:site_occupation}
\end{equation}
This normalization accounts for the different abundances of the eight vertex types and allows their relative propensity to host skyrmion cores to be compared.
Due to open boundary conditions, partially-disconnected sites can appear near the outer boundaries of the Penrose lattice.
As these partially-disconnected sites cannot be classified over the eight vertex types of the Penrose tiling, we restrict the occupation fraction calculation to a rhombi-enclosed bulk mask.
The details of this bulk mask are discussed in Appendix =\ref{sec:penrose_construction}.
A skyrmion core can extend over several vertices of different types.
For each identified core $c$, we select the $n_c$ vertices with $S_i^z <-0.6$ belonging to that core and calculate their centroid, $\overline{\mathbf{r}}_c=n_c^{-1}\sum_{i\in c}\mathbf{r}_i$.
The lattice vertex nearest to $\overline{\mathbf{r}}_c$ is assigned as the skyrmion center.

To examine the overall dependence of the skyrmion occupation fraction $p_\eta$ on the DMI strength $D$, we further average $p_\eta(D,H_z)$ over the magnetic fields for which the SkX state is obtained:
\begin{equation}
    \overline{p}_\eta(D) = \frac{1}{N_{\rm SkX}(D)} \sum_{H_z\in{\rm SkX}(D)} p_\eta(D,H_z),
    \label{eq:average_site_occupation}
\end{equation}
where $N_{\rm SkX}(D)$ denotes the number of sampled magnetic-field values belonging to the SkX region at a given $D$.

\begin{figure}[t]
    \centering
 \includegraphics[width=0.9\columnwidth]{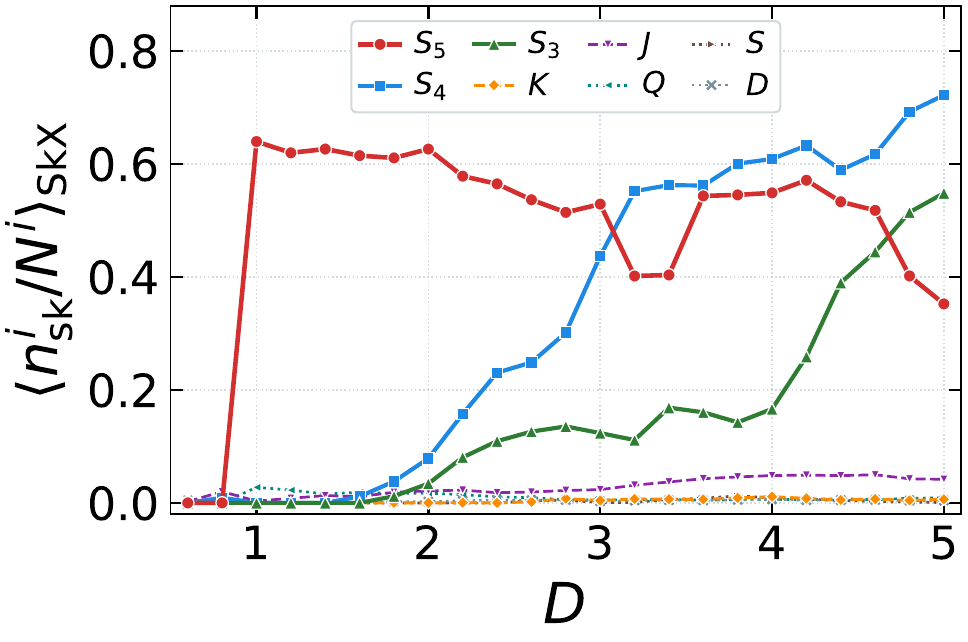}%
    \caption{
 Dependence of the skyrmion-core occupation fraction $\braket{n_{\rm sk}^i/N^i}_{\rm SkX}$ on the DMI strength $D$ for the eight inequivalent vertex types of the Penrose lattice. 
    The occupation fractions are averaged over the magnetic fields within the SkX region at each $D$.
    }
 \label{fig:dominant_site_D}
\end{figure}

Figure~\ref{fig:dominant_site_D} shows $\overline{p}_\eta(D)$ for the eight vertex types.
The results reveal a pronounced dependence of the preferred skyrmion-core positions on the local vertex environment.
At relatively small DMI strengths within the SkX region, the $S_5$ vertices exhibit a particularly large occupation fraction.
As $D$ increases, the occupation fractions of other vertex types, especially $S_4$ and $S_3$, become more prominent.
Thus, the preferred vertex types change with DMI strength within the region classified as SkX by Table~\ref{tab:phase_classification}, subject to the limitations of the high-DMI classification discussed above.

The evolution of the occupation fractions can be understood qualitatively by considering the competition between the characteristic skyrmion size and the available local environments.
At relatively small $D$, skyrmions are spatially extended, and their cores preferentially occupy a restricted set of vertex environments. With increasing $D$, the characteristic skyrmion size decreases and the number of skyrmions increases, as indicated by Fig.~\ref{fig:phase_diagram}(b).
The resulting denser skyrmion configurations can accommodate cores at additional vertex types.
In this regime, both the local geometry and the spatial arrangement of neighboring skyrmions are expected to influence the core positions.

\begin{figure}[H]
    \centering
 \includegraphics[width=0.9\columnwidth]{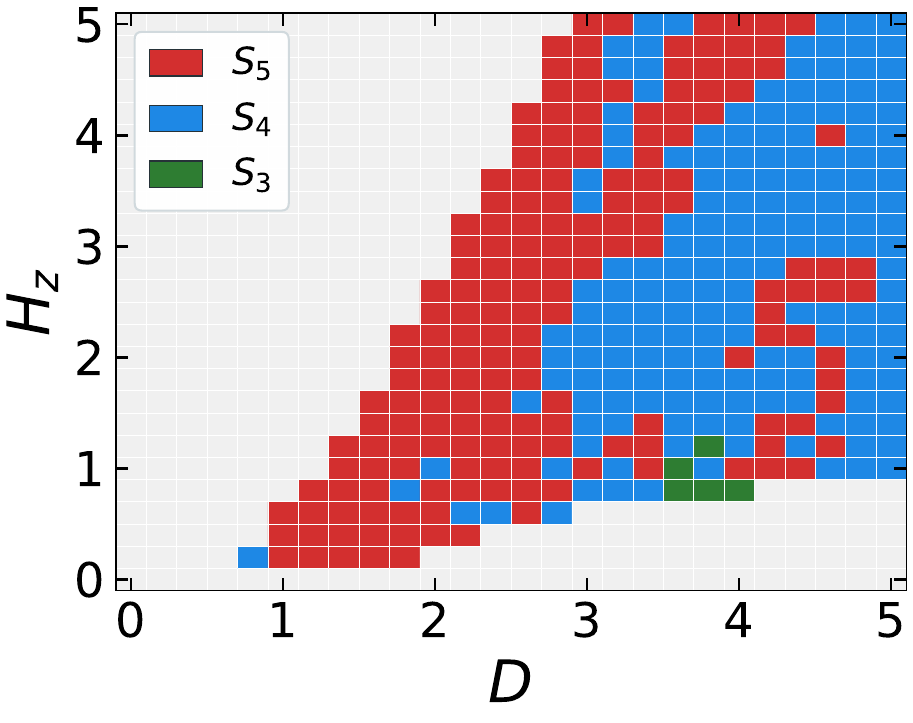}%
    \caption{Dominant vertex type of the Penrose lattice in the $D$--$H_z$ plane, determined by the skyrmion-core occupation fraction $n_{\rm sk}^i/N^i$. The uncolored regions correspond either to non-SkX states or to configurations in which the most highly occupied vertex type is not among $S_3$, $S_4$, and $S_5$.}
    \label{fig:dominant_site_heatmap}
\end{figure}

To visualize the combined effects of the magnetic field and DMI strength, Fig.~\ref{fig:dominant_site_heatmap} shows the vertex type with the largest occupation fraction $p_\eta(D,H_z)$ at each parameter point.
The preferred vertex type changes across the SkX region, demonstrating that the spatial organization of skyrmion cores is tunable by both $D$ and $H_z$.
In particular, the $S_5$ vertices are favored over a broad parameter range, whereas regions dominated by $S_4$ and $S_3$ vertices emerge as the DMI strength increases.
These changes describe the preferred core positions within the region classified as SkX; a change in the dominant vertex type alone does not establish a transition between distinct magnetic phases.

\begin{figure}[t]
    \centering
 \includegraphics[width=\columnwidth]{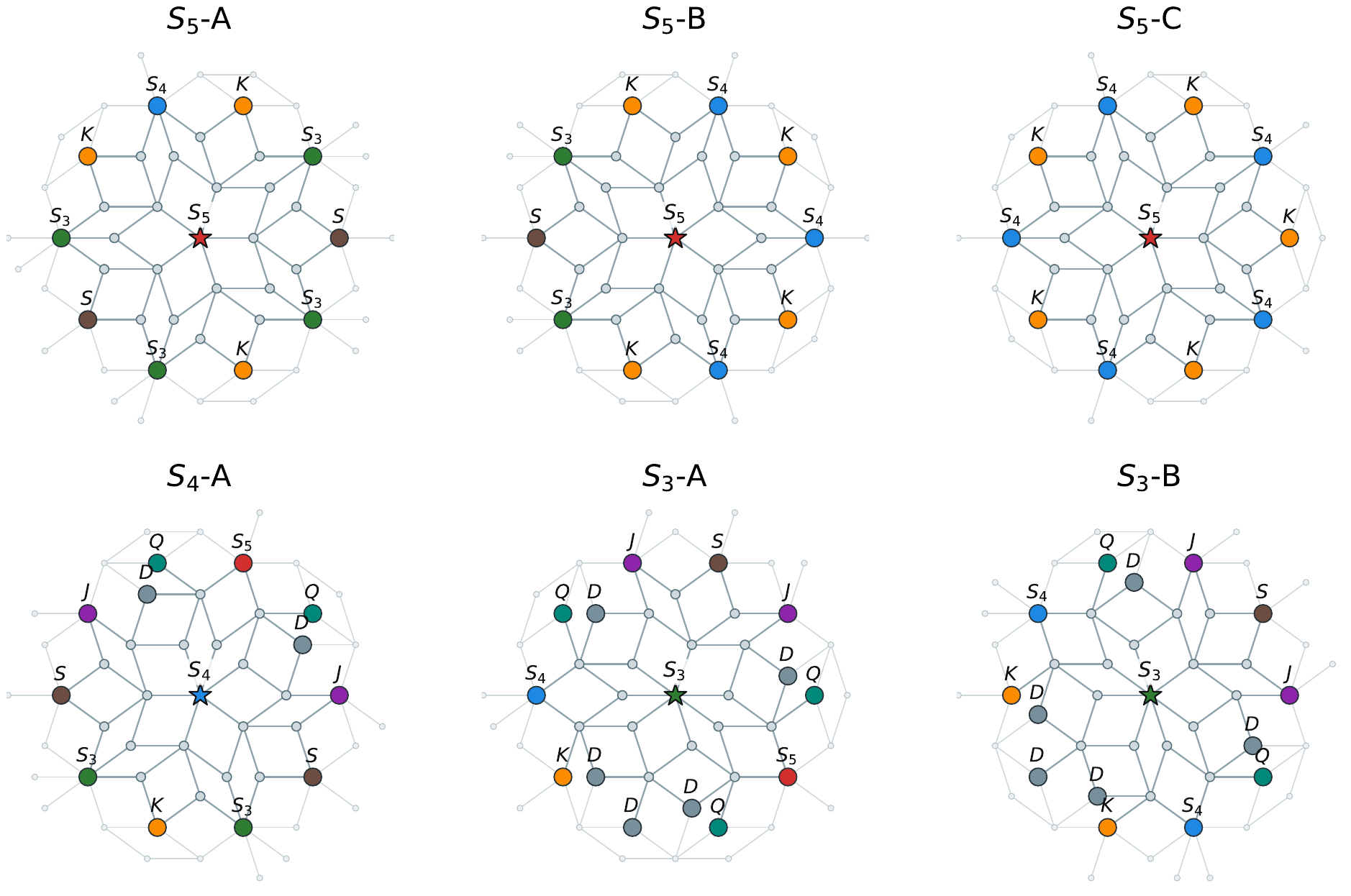}%
    \caption{Local 3-hop environments up to the third-nearest neighbor of $S_3/S_4/S_5$ centers taken at $N=5056$.}
    \label{fig:3hop_vertices}
\end{figure}

Focusing on $S_3$, $S_4$, and $S_5$ sites, we observe the local environment of these vertices up to the third-nearest neighbor. 
Figure~\ref{fig:3hop_vertices} shows the 6 different local environments formed from each of these lattice sites.
In our $S$-centered tiling, the $S_5$-C environment does not show up at $N=1961$ lattice sites and only shows up for higher lattice sizes.
In light of this, we use $N=5056$ lattice sites for the rest of the results in this subsection.

\begin{figure}[t]
    \centering
 \includegraphics[width=0.9\columnwidth]{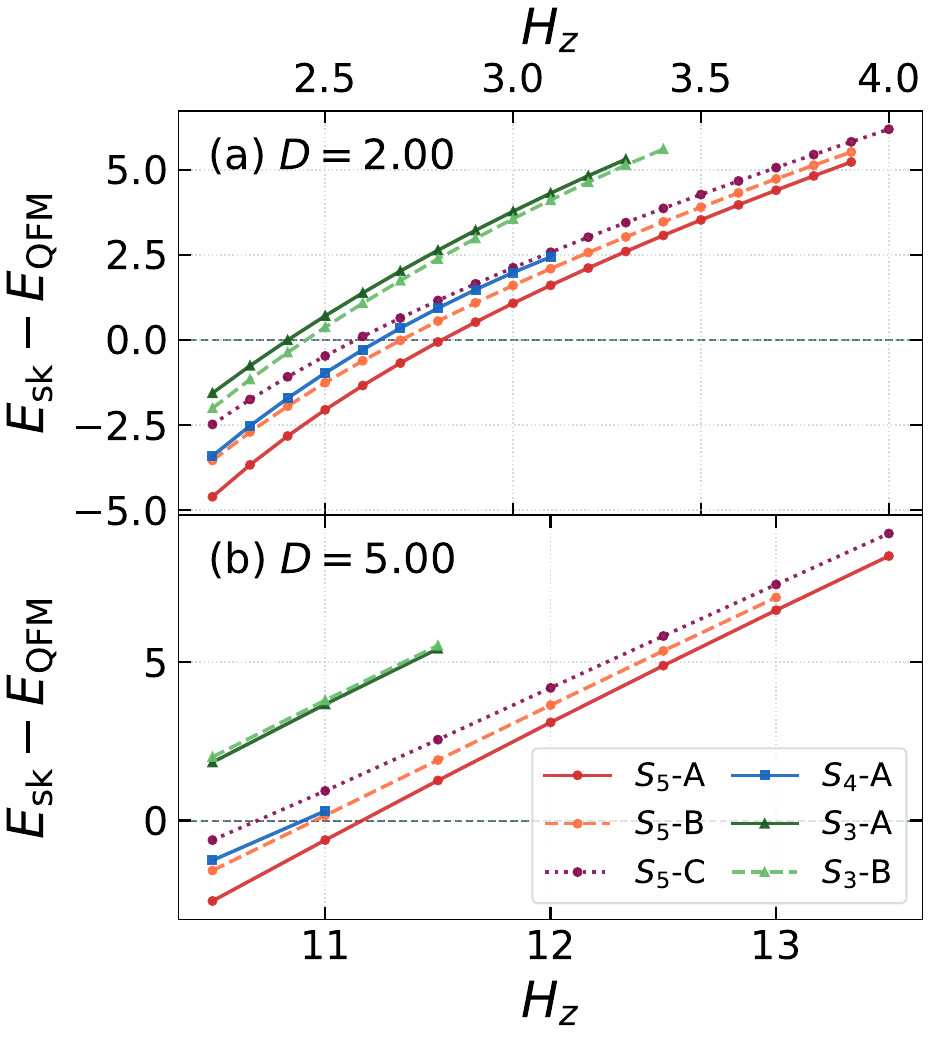}%
    \caption{Energy difference $\Delta E=E_{\rm sk}-E_{\rm QFM}$ between a relaxed skyrmion-containing configuration and the QFM reference as the magnetic field $H_z$ is increased, for (a) $D=2$ and (b) $D=5$. The colors distinguish the six local environments shown in Fig.~\ref{fig:3hop_vertices}.}
    \label{fig:isolated_skx}
\end{figure}

We seed a single isolated skyrmion with skyrmion radius $r_{\rm sk}$ on a relaxed QFM background at low-DMI $D=2$ ($r_{\rm sk} = 2.2$) and high-DMI $D=5$ ($r_{\rm sk}=2$) with no thermal noise.
Figure~\ref{fig:isolated_skx} shows the energy difference $\Delta E=E_{\rm sk}-E_{\rm QFM}$ between the relaxed skyrmion-containing configuration and the QFM reference as a function of $H_z$.
As in Sec.~\ref{sec:metastability}, we increase the field in steps of $\Delta H_z=0.05$ for $D=2$ and $\Delta H_z=0.1$ for $D=5$ and use the relaxed configuration at the preceding field as the next initial state.
The last recorded data on the graph signifies the last $H_z$ at which the seeded skyrmion remains metastable.
It follows that the first field for skyrmion-annihilation starts one step above the last recorded data.

Among the six environments examined, $S_5$-A has the lowest $\Delta E$ for both DMI strengths over the field ranges where the corresponding configurations can be compared.
The $S_5$-seeded configurations also persist to higher fields than the $S_3$- and $S_4$-seeded configurations shown in Fig.~\ref{fig:isolated_skx}.
Energetic preference and persistence under an increasing field are distinct properties: the environment with the lowest energy difference need not have the highest annihilation field.
Moreover, the energy differences do not follow a universal ordering by vertex type; some $S_4$ configurations lie below some $S_5$ configurations.
Where $\Delta E<0$, the skyrmion-containing configuration is lower in energy than the chosen QFM reference, so that reference cannot be identified as the ground state at those parameters.

These isolated-skyrmion results demonstrate that local geometry affects both the energy and field-dependent metastability of the seeded configurations.
They do not, by themselves, determine the vertex-resolved occupation fractions in a denser skyrmion ensemble, where interactions between skyrmions and their collective arrangement can also matter.
Likewise, the DMI effective field of the uniformly polarized reference state in Fig.~\ref{fig:penrose_sites} does not establish the energy barrier for skyrmion annihilation.

The site-selective organization of skyrmions highlights the role of the inequivalent local environments inherent to the Penrose lattice.
While previous studies have demonstrated geometry-dependent skyrmion pinning in other quasiperiodic lattices~\cite{christian2026quasicrystal}, the present results provide a vertex-resolved characterization of how the preferred core positions evolve with the magnetic field and DMI strength in the Penrose geometry.

\subsection{Topological Hall response}
\label{sec:hall}

Finally, we examine the electronic Hall response associated with the noncoplanar spin configurations on the Penrose lattice.
Conduction electrons moving through a noncoplanar magnetic texture can acquire geometrical Berry phases through their coupling to the localized spins, giving rise to a transverse electronic response~\cite{Ye1999,Ohgushi2000,Neubauer2009}.
Since the Penrose lattice lacks translational periodicity, we employ a real-space formulation to characterize the electronic states in the presence of the numerically obtained spin configurations~\cite{Loring2010,Huang2018,He2019}.

We consider the Kondo lattice Hamiltonian in the strong-coupling region with $t_{\rm hop}=1$ and $J_{\rm H}=10$~\cite{Hamamoto2015}:
\begin{equation}
    \begin{split}
        \mathcal{H}_{\rm K} =
        &-t_{\rm hop}\sum_{\langle i,j\rangle,\sigma}\left(c_{i\sigma}^{\dagger}c_{j\sigma}+{\rm h.c.}\right)\\
        &-\frac{J_{\rm H}}{2} \sum_i \mathbf{S}_i\cdot \left(c_i^{\dagger}\mathbf{\sigma}c_i\right),
    \end{split}
    \label{eq:kondo}
\end{equation}
where $c_{i\sigma}^{\dagger}$ ($c_{i\sigma}$) creates (annihilates) an electron with spin
$\sigma$ at site $i$, and $\mathbf{\sigma}$ denotes the vector of Pauli matrices.
The hopping amplitude $t_{\rm hop}$ connects nearest-neighbor sites of the Penrose lattice, while $J_{\rm H}$ represents the exchange coupling between the conduction electrons and localized spins.
The electronic Hamiltonian contains neither orbital Peierls phases nor explicit spin--orbit coupling. The Hall response considered here therefore originates from the noncoplanar spin texture and is referred to as the topological Hall response~\cite{Bruno2004,Hamamoto2015}.

\begin{figure}[H]
    \centering
 \includegraphics[width=0.9\columnwidth]{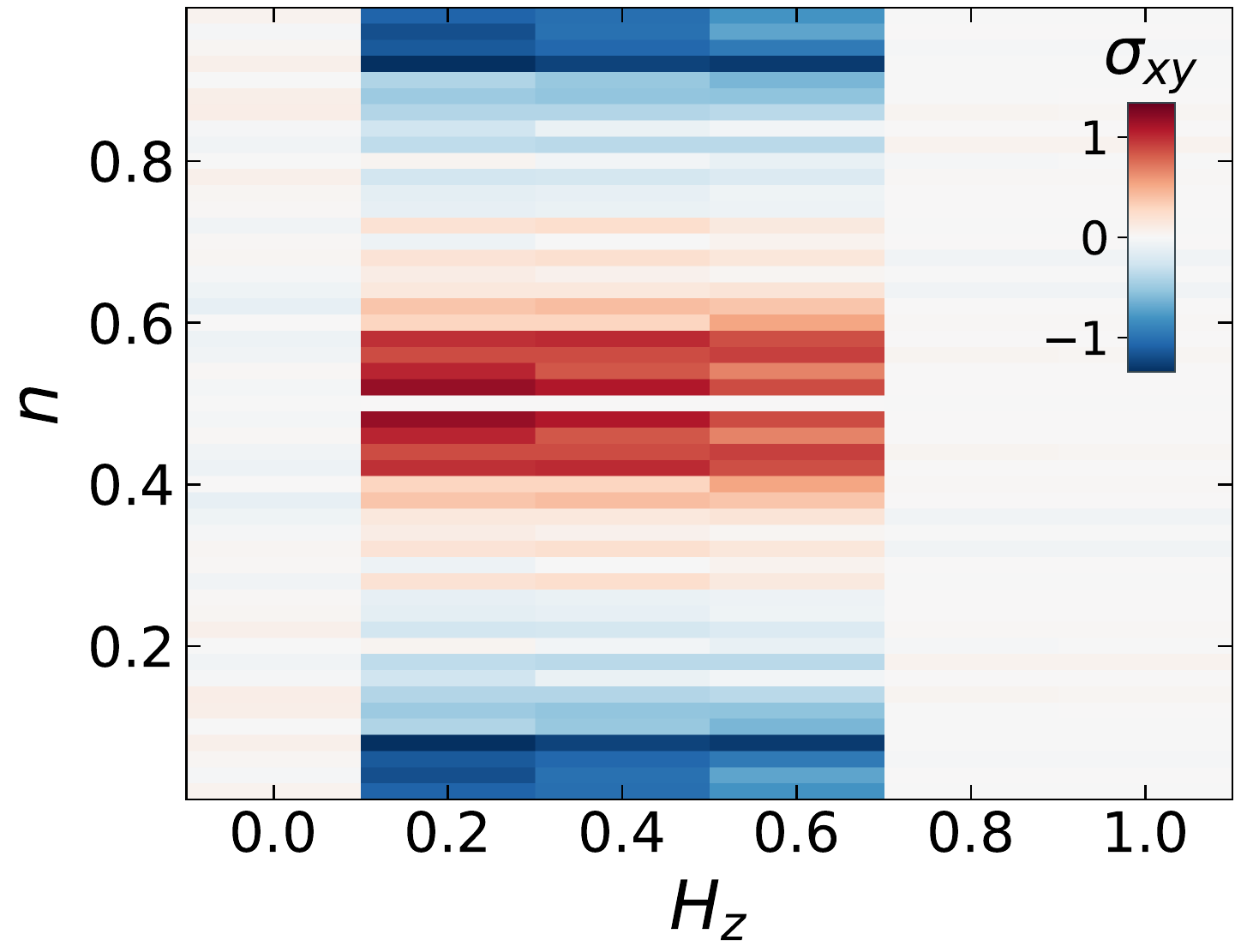}%
    \caption{Color map of the topological Hall response $\sigma_{xy}$ in units $e^2/h$ as a function of the magnetic field $H_z$ and electron filling $n$ at $D=1$, calculated using the relaxed spin configurations obtained from ground state simulations as presented on Fig.~\ref{fig:phase_diagram}.}
    \label{fig:sigma_xy}
\end{figure}

To characterize the topological Hall response without crystal momentum, we use a real-space Kubo formulation ~\cite{Kubo1957},
\begin{equation}
    \begin{split}
       \sigma_{xy} &= \frac{2\pi}{\Omega} \frac{e^2}{h} \sum_{n \neq m} (f_n - f_m) K_{nm} \\
       K_{nm} &= -\frac{\operatorname{Im}\!\left[\langle n | v_x | m \rangle \langle m | v_y | n \rangle\right]}{(E_n - E_m)^2 + \eta^2},
    \end{split}
\end{equation}
where $\Omega$ is the area of the finite sample and $v_\alpha=-i[r_\alpha,\mathcal{H}_{\rm K}]$ is the velocity operator for $\alpha\in\{x,y\}$ in units with $\hbar=1$.
To separate the interior response from boundary contributions under open boundary conditions, we introduce a bulk mask composed of a closed-rhombic tiling by ignoring outer boundary sites from calculations.
The specifics of the bulk masking is defined in Appendix~\ref{sec:penrose_construction}.
With a projection operator $P_{\rm bulk}$, we restrict the $x$-velocity operator as follows:
\begin{equation}
    \begin{split}
        P_{\rm bulk} &= \sum_\sigma\sum_{i\in{\rm bulk}}\ket{i,\sigma}\bra{i,\sigma} \\
        v_x^{\rm bulk} &= \frac{1}{2}\left(P_{\rm bulk}v_x + v_xP_{\rm bulk}\right)
    \end{split}
\end{equation}
Using the corresponding bulk area $\Omega_{\rm bulk}$ for normalization, we evaluate the topological Hall conductivity as
\begin{equation}
    \begin{split}
       \sigma_{xy} &= \frac{2\pi}{\Omega_{\mathrm{bulk}}} \frac{e^2}{h} \sum_{n \neq m} (f_n - f_m) K_{nm} \\
       K_{nm} &= -\frac{\operatorname{Im}\!\left[\langle n | v_x^{\mathrm{bulk}} | m \rangle \langle m | v_y | n \rangle\right]}{(E_n - E_m)^2 + \eta^2}.
    \end{split}
    \label{eq:kubo_bulk}
\end{equation}
In Eq.~\eqref{eq:kubo_bulk}, $\eta=0.05t_{\rm hop}$ is the broadening parameter.
We use Fermi--Dirac occupation factors $f_n=\{\exp[(E_n-\mu)/(k_{\rm B}T)]+1\}^{-1}$ at $T=0.01t_{\rm hop}$.
At finite temperature $T>0$, the chemical potential $\mu$ satisfies $\sum_n f_n = N_e$, where $N_e=2Nn$ is the number of electrons for a nominal filling fraction $n$.
Figure~\ref{fig:sigma_xy} shows the calculated topological Hall response as a function of the electron filling $n$ and magnetic field $H_z$ at $D=1$.
The electronic states are evaluated using the ground state spin configurations at $(D, H)$ as seen in Fig.~\ref{fig:phase_diagram}.
These ground states cover all three detected phases: spiral ($H=0$), SkX ($H\in[0.2, 0.6]$), and QFM ($H\in[0.8, 1.0]$).
The calculated Hall response mirrors this phase partitioning as responses attained from the spin configurations in the SkX region are generally more pronounced than in other regions.
In addition, the response exhibits a pronounced dependence on the electron filling, including changes in both magnitude and sign.
Relatively large values appear in certain low-filling regions, whereas the response is suppressed over other ranges of the filling.

\begin{figure}[H]
    \centering
 \includegraphics[width=0.9\columnwidth]{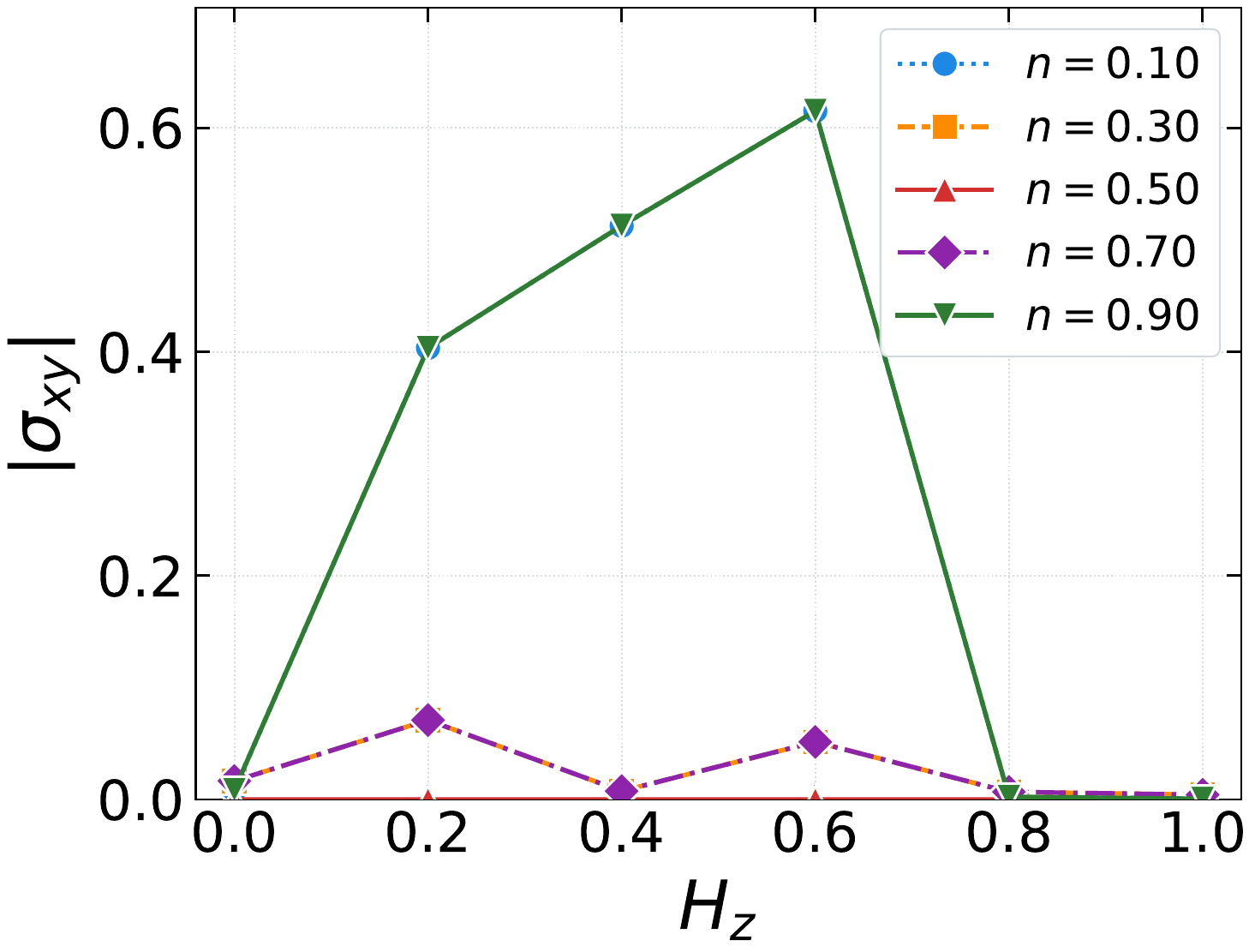}%
    \caption{Magnetic-field dependence of the magnitude of the topological Hall response, $|\sigma_{xy}|$ in units $e^2/h$, at $D=1$ for electron filling fractions $n=0.1$, $0.3$, $0.5$, $0.7$, and $0.9$. Response calculations were done using the ground state spin configuration at $(D, H)$.}
    \label{fig:sigma_xy_vs_n}
\end{figure}

The magnetic-field dependence is also nonuniform. 
The electronic Hall response mirrors the transitions from spiral to SkX to QFM, where only the spin configurations in the SkX range ($H\in[0.2, 0.6]$) exhibits a topological response.
As shown in Fig.~\ref{fig:phase_diagram}, this evolution is accompanied by a reduction in the magnitude of the skyrmion number.
The corresponding variation in the electronic response indicates that the transverse electronic properties are sensitive to changes in the underlying spin texture.

The dependence on electron filling is consistent with previous work on skyrmions in a quasiperiodic lattice~\cite{christian2026quasicrystal}.
Figure~\ref{fig:sigma_xy_vs_n} shows $|\sigma_{xy}|$ as a function of the magnetic field for selected fillings.
Similar to Fig.~\ref{fig:sigma_xy}, the topological Hall response presented in Fig.~\ref{fig:sigma_xy_vs_n} was calculated using the relaxed spin configuration for the ground state at $(D, H)$.
The response is relatively large at $n=0.1$ and $0.9$ over part of the field range, smaller at $n=0.3$ and $0.7$, and approximately zero at half-filling ($n=0.5$) within the numerical resolution.

These results demonstrate that noncoplanar spin configurations on the Penrose lattice can produce a finite real-space transverse electronic response.
While the Penrose lattice exhibits topological textures only on a certain range of magnetic field magnitudes, the dependence of the topological Hall response on electron filling provides an additional characterization of the dense skyrmion textures beyond their magnetic properties.

\section{Summary}
\label{sec:summary}

We have investigated magnetic skyrmions on a two-dimensional Penrose lattice using a classical Heisenberg model with DMI and an external magnetic field.
By performing LLG simulations, we have obtained a magnetic phase diagram consisting of spiral, SkX, and QFM states.
The skyrmion cores form a spatially nonuniform arrangement on the quasiperiodic substrate.

Our main finding is the pronounced dependence of skyrmion-core positions on the local vertex geometry.
By classifying the cores according to the eight inequivalent vertex types of the Penrose lattice, we have demonstrated that skyrmions preferentially occupy particular local environments. 
The preferred vertex types change systematically with the DMI strength and magnetic field. 
For the isolated-skyrmion configurations examined, $S_5$-A has the lowest energy difference relative to the QFM reference, while the $S_5$-seeded configurations persist to higher fields than the $S_3$- and $S_4$-seeded configurations shown.
The energetic preference and field-dependent persistence should be distinguished, and neither alone determines the occupation fractions in a denser skyrmion ensemble.
These results show that magnetic interactions and local quasiperiodic geometry influence the preferred skyrmion-core positions, subject to the limitations of the high-DMI classification.

We have also found that skyrmion configurations can persist as metastable states beyond the field range where the SkX state is energetically favored.
With increasing magnetic field, the skyrmion number decreases in a stepwise manner as the spin configuration approaches the QFM state.
Furthermore, calculations based on a Kondo lattice model reveal a filling-dependent real-space electronic response associated with the noncoplanar spin textures.
Our findings establish the importance of inequivalent local vertex environments in determining the spatial organization of skyrmions and provide a basis for exploring geometry-dependent magnetic textures and their electronic properties in quasiperiodic systems.

\section*{Data Availability Statement}
The source code used for the simulations are not made available to the public. Requests for further data can be forwarded to the corresponding author.

\begin{acknowledgments}
This research was supported by JSPS KAKENHI Grant Numbers JP22H00101, JP23H04869, and JP26K22277, and by JST CREST (JPMJCR23O4 and JPMJCR2641) and JST FOREST (JPMJFR2366). 
\end{acknowledgments}

\appendix

\section{Penrose Lattice Construction} \label{sec:penrose_construction}

\begin{figure*}[t]
 \centering
 \includegraphics[width=0.9\textwidth]{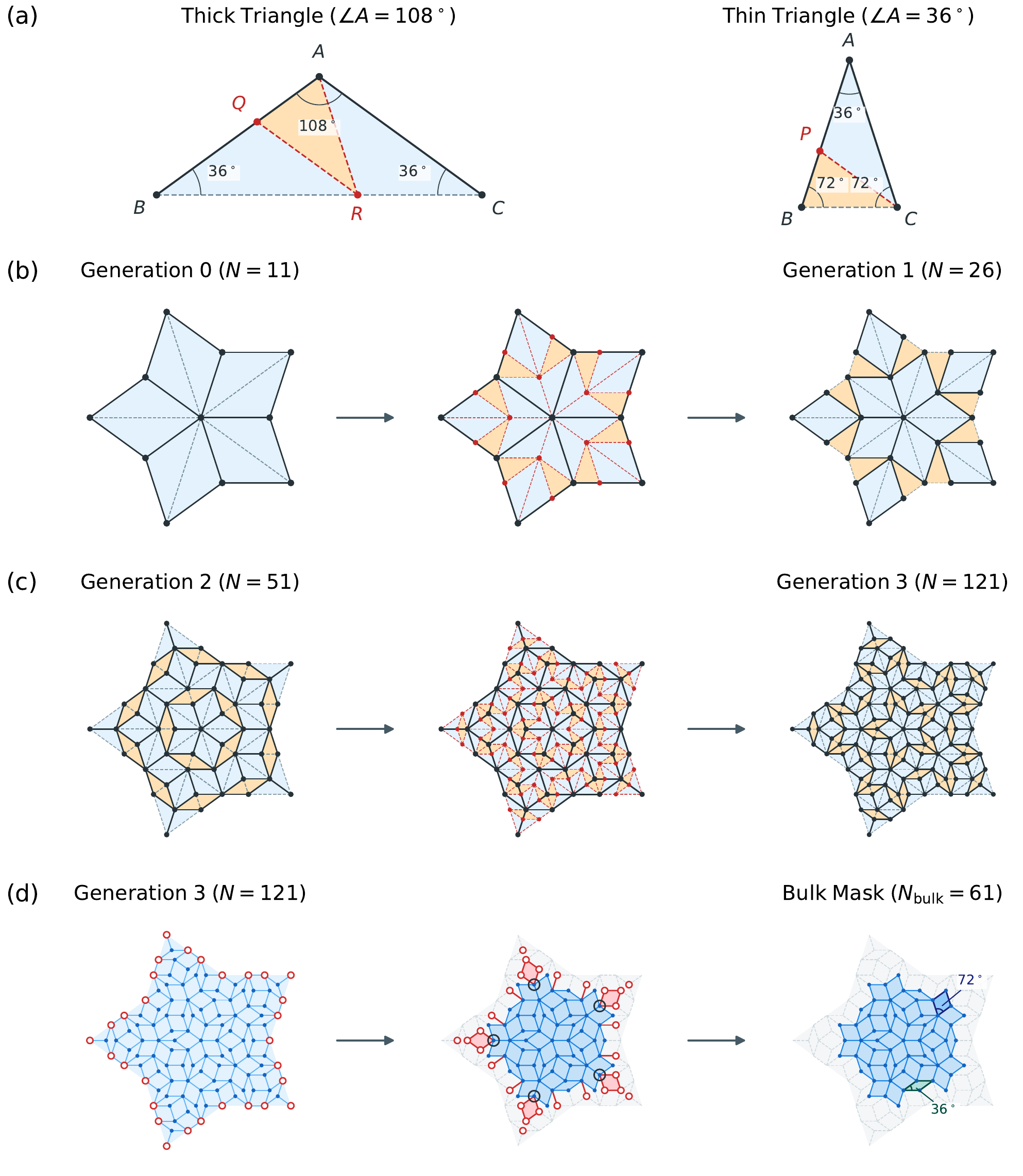}%
 \caption{(a) Robinson triangle decomposition for thick and thin triangles~\cite{RobinsonTriangles}.
 (b) The transition from Generation 0 to Generation 1 of the Penrose lattice construction via Robinson triangle decomposition.
 (c) The transition from Generation 2 to Generation 3 of the Penrose lattice construction via Robinson triangle decomposition.
 (d) Bulk mask construction on Generation 3 ($N=121$).}
    \label{fig:penrose_construction}
\end{figure*}

A complete Penrose lattice is composed of thick and thin rhombi with angles $108^\circ$--$72^\circ$ and $144^\circ$--$36^\circ$, respectively.
Dividing a thick rhombus along its longer diagonal gives two thick Robinson triangles with angles $108^\circ$, $36^\circ$, and $36^\circ$; dividing a thin rhombus along its shorter diagonal gives two thin Robinson triangles with angles $36^\circ$, $72^\circ$, and $72^\circ$.
As shown in Fig.~\ref{fig:penrose_construction}(a), a thick triangle can be decomposed into two thick triangles and one thin triangle, whereas a thin triangle can be decomposed into one thick triangle and one thin triangle~\cite{RobinsonTriangles}.

A larger Penrose lattice can be formed by applying this Robinson triangle decomposition to a smaller Penrose lattice.
After decomposition, two thick (thin) triangles can be joined along their common base to form a thick (thin) rhombus; this shared base becomes the longer (shorter) diagonal of the rhombus.
The triangle decomposition is applied to all rhombi to generate the next tiling.
In this section, each decomposition is called a generation.
The zeroth generation is a basic Penrose tile centered on an $S$ vertex.
Figure~\ref{fig:penrose_construction}(b) shows the decomposition from Generation 0 to Generation 1.
Since only thick rhombi are involved in this decomposition, we show another generational transition from Generation 2 to Generation 3 in Fig.~\ref{fig:penrose_construction}(c) where both thin and thick rhombi are involved.

The Robinson triangle decomposition can create incompletely-connected lattice sites on the outer boundary of the Penrose lattice.
These incomplete lattice sites do not have the full connections that would allow them to be classified as one among the 8 lattice sites.
An example of this is a singular site at the pointed vertex as seen on Generation 3 at Fig.~\ref{fig:penrose_construction}(c).
As a consequence, calculations with bulk area calculation or site classifications would require proper bulk mask construction.
In this paper, we follow a two-step construction for the bulk area, visualized in Fig.~\ref{fig:penrose_construction}(d) for Generation 3 ($N=121$).
First, we remove all the outer boundary sites as they are not fully-connected and cannot be categorized within the eight vertices described in Fig.~\ref{fig:penrose_sites}.
Then, we further clean up the bulk mask by restricting it to fully-enclosed and connected rhombi, where any disconnected sites or rhombi are excluded on the bulk mask.
The resulting bulk mask in the rightmost part of Fig.~\ref{fig:penrose_construction}(d) is entirely composed of connected thin and thick rhombi.
The bulk area of a single thin (thick) rhombus is $0.5878a^2$ ($0.9511a^2$) as defined by $a^2\sin\theta$, where $\theta$ is the smaller angle of the rhombus.
As a consequence the bulk area is calculated simply based on the number of thin $N_{\rm thin}$ and thick rhombi $N_{\rm thick}$, and adding up their corresponding areas.
\begin{equation}
    \Omega_{\rm bulk} = \left[N_{\rm thin}\sin\left(\frac{\pi}{5}\right) + N_{\rm thick}\sin\left(\frac{2\pi}{5}\right)\right]a^2
\end{equation}
Regardless of lattice size, we preserve the definition of the lattice unit $a=1$ as the distance between connected sites.
This allows us to scale the physical size of the finite patch with the corresponding lattice unit after decomposition, e.g. $\Omega_{\rm bulk}(N=1961)\,\approx 1337a^2$ and $\Omega_{\rm bulk}(N=5056)\,\approx 3690a^2$.

\section{Lattice Size Dependence} \label{sec:size_dependence}

\begin{figure}[H]
    \centering
 \includegraphics[width=0.9\columnwidth]{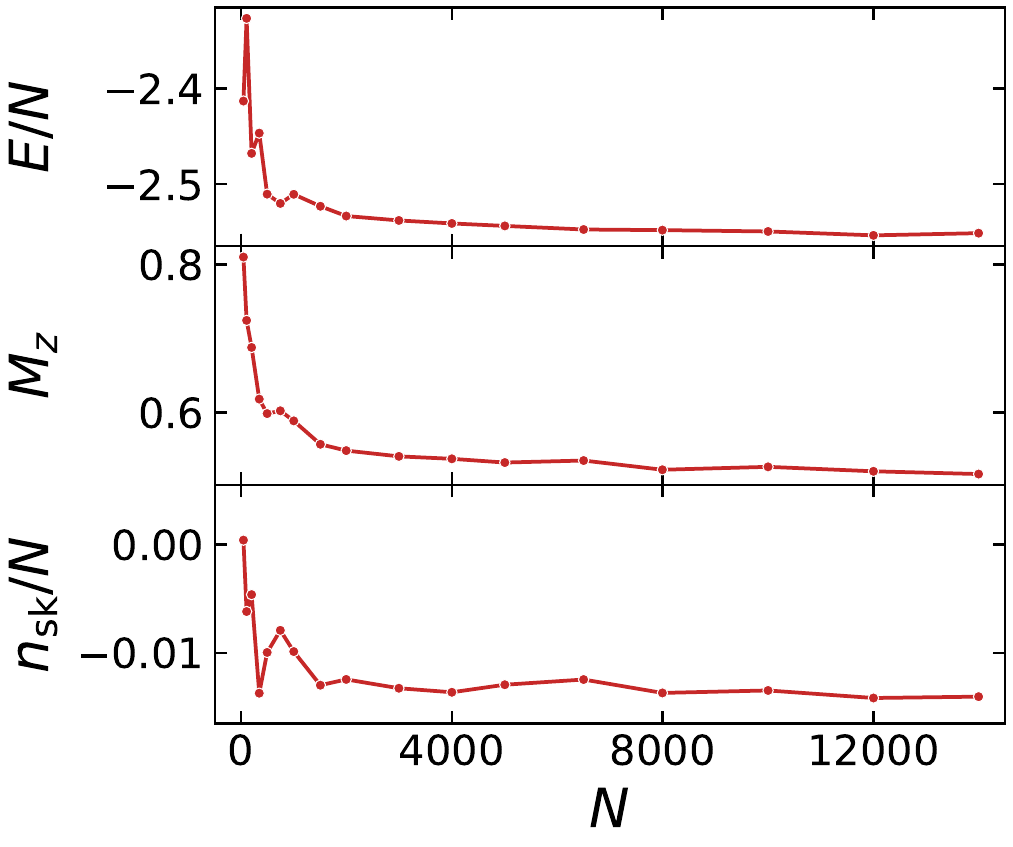}%
    \caption{Lattice-size dependence of the energy per site $E/N$, magnetization per site $M_z$, and skyrmion density $n_{\rm sk}/N$ for SkX-initialized simulations at $D=1$ and $H_z=0.4$.}
    \label{fig:size_dep}
\end{figure}

We examine finite-size effects for the Penrose patches with open boundary conditions by performing simulations at increasing lattice size $N$ for $D=1$ and $H_z=0.4$, where a SkX configuration is obtained.
Each simulation is initialized with a skyrmion ansatz of radius $r_{\rm sk}=3a$ at every $S_5$ site.
Figure~\ref{fig:size_dep} shows the system-size dependence of the energy per site, magnetization per site, and skyrmion density.
These quantities approach approximately size-independent values as $N$ increases, suggesting convergence of these bulk-averaged observables at this parameter set.
This analysis does not establish the size convergence of the vertex-resolved occupation fractions or the magnetic phase boundaries.

\bibliography{references} 

\end{document}